\documentclass[preprint,onecolumn,nofootinbib]{revtex4}
\pdfoutput=1
\usepackage[colorlinks=true,linkcolor=blue,urlcolor=blue,filecolor=black,citecolor=blue,pdfstartview=FitV,pdftitle={},pdfsubject={},pdfkeywords={},pdfpagemode=None,bookmarksopen=true]{hyperref}
\usepackage{graphicx}
\usepackage{amsmath}
\usepackage{amsfonts}
\usepackage{amssymb,ulem}
\usepackage{color,xcolor}%
\usepackage{CJK}
\usepackage{subfigure}

\usepackage{dcolumn}
\newcommand{\f}{\begin{equation}}
\newcommand{\ff}{\end{equation}}
\newcommand{\fa}{\begin{eqnarray}}
\newcommand{\ffa}{\end{eqnarray}}

\begin{document}
\title{Critical collapse of a massless scalar field in an effective theory for Bardeen black holes}

\author{Wen-Zheng Chen$^{1}$}
\thanks{mx120240363@stu.yzu.edu.cn}
\author{Shulan Li$^{2}$}
\thanks{shulanli.yzu@gmail.com}
\author{Zhe Yang$^{1}$}
\thanks{yzar55@stu2021.jnu.edu.cn}
\author{Jian-Pin Wu$^{1}$}
\thanks{jianpinwu@yzu.edu.cn, corresponding author} 
\author{Yu-Qi Lei$^{2,3}$}
\thanks{yuqi\_lei@shu.edu.cn, corresponding author}
\affiliation{
 $^1$\mbox{Center for Gravitation and Cosmology, College of Physical Science and Technology,} \mbox{Yangzhou University, Yangzhou 225009, China}\\
 $^{2}$\mbox{Department of Physics, Shanghai University, Shanghai 200444, China}\\
 $^{3}$\mbox{Department of Mathematics, Shanghai University, Shanghai 200444, China}
}

\begin{abstract}

In this paper, we construct an effective theory in the covariant Hamiltonian framework, in which the static, spherically symmetric vacuum solutions belong to the Bardeen family characterized by the parameter $q$, a length scale in the effective Hamiltonian constraint. The theory reduces to GR in the limit $q\to0$. Coupling a massless scalar field to this theory, we study its critical collapse numerically. The numerical analysis shows that the collapse of a massless scalar field in this effective theory exhibits Type~I critical behavior: the mass evaluated when the collapse criterion is met approaches a finite lower bound as the initial amplitude approaches its critical value from the supercritical side. The lower bound is larger for the larger value of $q$. On a late slice after the collapse criterion is met, the numerical metric function is found to follow the Bardeen form closely over the exterior region examined. In the near-horizon region the Misner--Sharp mass follows the corresponding Bardeen profile, whereas the Schwarzschild metric function with the same mass parameter does not.

\end{abstract}

\maketitle
\tableofcontents

\section{Introduction}\label{section 1}

In general relativity (GR), the singularity theorem shows that gravitational collapse can lead to spacetime singularities under generic conditions \cite{Penrose:1964wq}. To avoid such singularities, regular black hole models have been proposed, in which the curvature invariants remain finite everywhere, see Ref.~\cite{Lan:2023cvz} for a review. The first model of this kind was introduced by Bardeen \cite{2767662}, and many others have been constructed since then \cite{Hayward:2005gi,Bambi:2013ufa,Frolov:2016pav,Ling:2021olm}.

Many of these models were first introduced at the level of the metric, which by itself does not specify the underlying dynamics. The Bardeen geometry was later interpreted as a solution of GR coupled to a specific nonlinear electrodynamics, in which the regularization parameter plays the role of a magnetic charge \cite{Ayon-Beato:2000mjt}. Nonlinear electrodynamics has since been widely used to support other regular black holes \cite{Fan:2016hvf,Nojiri:2017kex,Bronnikov:2017sgg}. In this approach, the regularization relies on a particular matter source, and the energy conditions satisfied or violated by such sources have been discussed extensively \cite{Lan:2023cvz}. An alternative is to modify the gravitational dynamics itself. For instance, in theories with an infinite tower of higher-curvature corrections in five or more dimensions, regular black holes arise as vacuum solutions \cite{Bueno:2024dgm} and can form from the collapse of thin shells \cite{Bueno:2024zsx}. The formation of regular black holes from pressureless stars and thin shells has also been shown in four-dimensional nonpolynomial gravities \cite{Bueno:2025zaj}.

Another route to modified gravitational dynamics is the covariant effective Hamiltonian framework for spherically symmetric gravity \cite{Zhang:2024khj,Zhang:2024ney}. This framework was developed to resolve the long-standing issue of general covariance in effective models motivated by canonical quantum gravity \cite{Rovelli:1997yv,Thiemann:2001gmi,Han:2005km}. Requiring that the gauge transformations generated by the effective Hamiltonian constraint correspond to diffeomorphisms of the spacetime metric leads to a set of covariance conditions, and solutions of these conditions give rise to new black hole spacetimes \cite{Zhang:2024khj,Zhang:2024ney}. The framework can also be extended to include matter couplings \cite{Zhang:2024ney,Yang:2025ufs}. Based on these results, Zhang and Cao developed a systematic method for reconstructing covariant dynamics from a prescribed one-parameter family of static, spherically symmetric metrics \cite{Zhang:2025ccx}. Once certain free functions are fixed, the method determines an effective Hamiltonian constraint for which the prescribed family constitutes the entire vacuum solution space, without the need for an exotic matter source. This inverse construction has been applied, for example, to a Minkowski-core regular black hole \cite{Chen:2026hmt}. More recently, the framework has been used to study gravitational collapse coupled to dust \cite{Ling:2026kjp} and dynamical black hole geometries sourced by null dust \cite{Zhang:2026tjc}.

Since black holes in nature are generally expected to form through gravitational collapse, it is important to investigate how regular black holes emerge dynamically. A particularly informative regime is the threshold of black hole formation, where critical phenomena occur. These phenomena were first discovered by Choptuik \cite{Choptuik:1992jv}, see Ref.~\cite{Gundlach:2025yje} for a review. Two types of critical behavior are usually distinguished. In Type~II behavior, the black hole mass can be arbitrarily small near the threshold, and the critical solution is continuously or discretely self-similar. In Type~I behavior, black hole formation sets in at a finite mass, giving rise to a mass gap, and the critical solution is typically static or periodic in time. The prototypical example of Type~II behavior is the collapse of a massless scalar field in GR. Near the threshold, the black hole mass obeys the scaling law $M_{\rm BH}\propto(p-p^*)^{\gamma}$ with a universal exponent $\gamma\approx0.37$, where $p$ parametrizes the initial data and $p^*$ denotes its critical value. The corresponding critical solution is discretely self-similar with an echoing period $\Delta\approx3.4$ \cite{Choptuik:1992jv}, which also imprints a periodic fine structure on the scaling law \cite{Hod:1996az}. At the threshold itself, the curvature grows without bound, and naked singularities are known to occur in related models of scalar field collapse \cite{Christodoulou:1994hg,Brady:1994aq}. Type~II behavior with continuous self-similarity has been found in the collapse of perfect fluids \cite{Neilsen:1998qc}. Type~I behavior, on the other hand, typically appears in systems that possess an intrinsic length scale, such as a Yang--Mills field \cite{Choptuik:1996yg} and massive scalar fields \cite{Brady:1997fj,Jimenez-Vazquez:2022fix}. In these systems, both types of behavior can occur within the same model, depending on the initial data.

Modifications of GR can introduce a length scale in the gravitational sector and may therefore alter the critical behavior even for a massless scalar field. A mass gap at the threshold was reported in several effective models of quantum gravitational collapse \cite{Husain:2008tc,Ziprick:2009nd,Kreienbuehl:2010vc}, and also in an analysis including one-loop quantum corrections near criticality \cite{Tomasevic:2025kqy}. In contrast, in a semiclassical loop quantum gravity model whose field equations remain scale invariant, the collapse of a massless scalar field exhibits Type~II behavior similar to that in GR \cite{Benitez:2020szx,Benitez:2021zjs}. A covariant polymerization scheme for scalar fields was subsequently proposed \cite{Gambini:2021uzf}, and for a massive scalar field in semiclassical loop quantum gravity both types of behavior were found, as in the classical case \cite{Xin:2026eoy}. These results suggest that the impact on critical collapse depends on how the modifications enter the dynamics.

The studies of regular black hole formation mentioned above mainly considered dust or thin shells \cite{Bueno:2024zsx,Bueno:2025zaj,Ling:2026kjp,Zhang:2026tjc}. A massless scalar field, which either disperses or collapses depending on its initial amplitude, is better suited to probing the threshold of black hole formation. It is therefore natural to ask which type of critical behavior governs the formation of a regular black hole when the only intrinsic length scale is the regularization parameter of the gravitational theory. The covariant effective Hamiltonian framework provides a convenient setting for this question, since the regularization is encoded in the Hamiltonian constraint and a massless scalar field can be coupled to it.

The paper is organized as follows. Sec.~\ref{section 2} reviews the covariant effective-Hamiltonian framework and constructs the Hamiltonian constraint for the Bardeen black hole. In Sec.~\ref{section 3}, we derive the evolution equations for a massless scalar field coupled to this effective theory and present the numerical results on its critical collapse. Finally, in Sec.~\ref{section 4}, we summarize and discuss the results of this paper. We set $G=c=1$ throughout.

\section{Effective theory of Bardeen black hole}\label{section 2}
In this section we review the covariant effective-Hamiltonian framework and construct the Hamiltonian constraint whose static, spherically symmetric vacuum solutions belong to the Bardeen family.

The spherically symmetric spacetime is based on a 4-dimensional manifold $\mathcal M\times \Sigma$ with $\Sigma\cong \mathcal M_1\times\mathbb S^2$. Here $\mathcal M_1$ denotes the 1-dimensional manifold corresponding to the radial direction, and $\mathbb S^2$ is the 2-sphere. Let $(x,\theta,\varphi)\in\mathcal M_1\times \mathbb S^2$ be the adapted coordinates. In this paper, instead, we employ variables adapted to canonical loop quantum gravity, which are canonically equivalent to these metric variables. They are denoted by $(K_I,E^I)$ with $I=1,2$. The variables $E^I$ encode the intrinsic geometry of $\Sigma$, while $K_I$ encode its extrinsic curvature, and the Poisson brackets among the variables are $\{K_1(x), E^1(y)\} = 2\delta(x,y), \{K_2(x), E^2(y)\} = \delta(x,y)$. The total Hamiltonian of the effective model is 
\begin{equation}
	\mathbb{H}=\int dx \{H_x N^x+H_{\rm eff} N\},
    \label{total Hamiltonian}
\end{equation}
where $H_x$ is the diffeomorphism constraint, $H_{\rm eff}$ is the Hamiltonian constraint, $N$ is the lapse function and $N^x$ is the shift vector. The constraint algebra is
\begin{equation}
    \begin{aligned}[b]
        \left\{ H_{x}[N_{1}^{x}],H_{x}[N_{2}^{x}] \right\} &= H_{x}\left[ N_{1}^{x}\partial_{x}N_{2}^{x}-N_{2}^{x}\partial_{x}N_{1}^{x} \right], \\
	\left\{ H_{x}[N^{x}],H_{\rm eff}[N] \right\} &= H_{\rm eff}\left[ N^{x}\partial_{x}N \right], \\
	\left\{ H_{\rm eff}[N_{1}],H_{\rm eff}[N_{2}] \right\} &= H_{x}\left[ \frac{\mu E^1}{(E^2)^2}\left( N_{1}\partial_{x}N_{2}-N_{2}\partial_{x}N_{1} \right) \right],
    \end{aligned}
    \label{constraint algebracl}
\end{equation}
where the factor $\mu$ is introduced as a phase-space function due to the modification of the Hamiltonian constraint. The corresponding spacetime metric is given by
\begin{equation}
{\rm d}s^2 = -N^2 {\rm d}t^2 + \frac{(E^2)^2}{\mu E^1} ({\rm d}x + N^x {\rm d}t)^2 + E^1({\rm d}\theta^2 + \sin^2 \theta {\rm d}\varphi^2 ). 
\label{spacetime metric}
\end{equation}
References \cite{Zhang:2024khj,Zhang:2024ney} show that the metric obtained from an effective Hamiltonian constraint of the following form is covariant,
\begin{equation}
		H^{\rm G}_{\rm eff} = -2E^2 \left[ \partial_{s_1} M_{\rm eff} + \frac{\partial_{s_2} M_{\rm eff}}{2} s_3 + \frac{\partial_{s_4} M_{\rm eff}}{s_4} s_5 + \mathcal{R} \right],
        \label{covarianc Hamiltonian}
\end{equation}
where $$s_1 = E^1,\quad s_2 = K_2,\quad s_3 = \frac{K_1}{E^2},\quad s_4 = \frac{\partial_x s_1}{E^2},\quad s_5 = \frac{\partial_x s_4}{E^2},$$ and $M_{\rm eff}$ is a function of $s_1, s_2$ and $s_4$, and $\mathcal{R}$ is an arbitrary function of $s_1$ and $M_{\rm eff}$. Covariance further requires that $M_{\rm eff}$ and $\mu$ satisfy
\begin{equation}
    \begin{aligned}[b]
        \frac{\mu s_1 s_4}{4} &= (\partial_{s_2} M_{\rm eff})\,\partial_{s_2}\partial_{s_4} M_{\rm eff} - (\partial_{s_4} M_{\rm eff})\,\partial_{s_2}^{2} M_{\rm eff}, \\
        0 &= (\partial_{s_2} \mu)\,\partial_{s_4} M_{\rm eff} - (\partial_{s_2} M_{\rm eff})\,\partial_{s_4} \mu,
    \end{aligned}
    \label{covariance equations}
\end{equation}
as given in Refs.~\cite{Zhang:2024khj,Zhang:2024ney}. Here $H^{\rm G}_{\rm eff}$ denotes the general form. Its specialization to the Bardeen family is denoted by $H^{\rm B}_{\rm eff}$, and this is the gravitational Hamiltonian constraint used below and in Sec.~\ref{section 3}.

The target geometry is the Bardeen family \cite{2767662,Ayon-Beato:2000mjt},
\begin{equation}
    \begin{aligned}[b]
        {\rm d}s^2 &= -f(x)\,{\rm d}t^2 + f(x)^{-1}\,{\rm d}x^2 + x^2\bigl({\rm d}\theta^2 + \sin^2\theta\,{\rm d}\varphi^2\bigr), \\
        f(x) &= 1-\frac{2 M_{\rm B} x^2}{(q^2+x^2)^{3/2}},
    \end{aligned}
    \label{Bardeen metric}
\end{equation}
where $M_{\rm B}$ is the mass parameter and $q$ is a length parameter in the metric. We do not interpret $q$ as a magnetic charge.

Following the reconstruction of Ref.~\cite{Zhang:2025ccx}, we obtain an effective Hamiltonian constraint for which the static, spherically symmetric vacuum solutions belong to this family,
\begin{equation}
   \begin{aligned}[b]
    H_{\rm eff}^{\rm B}
        =& \frac{1}{8 (E^1)^2 (E^2)^2 \left(E^1+q^2 \right)^{5/2}}
        \Big\{
        -4 E^1 \left(E^1+q^2\right)^4 \partial_x E^1 \partial_x E^2 \\
        & +E^2 \left(E^1+q^2\right)^3
        \big[4 E^1 \left(E^1+q^2\right) \partial_x^2 E^1
         +(E^1-2 q^2) (\partial_x E^1)^2 \big] \\
        & -8 (E^1)^4 (E^2)^2 K_1 K_2 \left(E^1+q^2\right) \\
        & +4 (E^2)^3\Big[2 q^8+5 q^6 E^1+3 q^4 (E^1)^2
         -q^2 (E^1)^3\big(4 (K_2)^2+1\big)
        -(E^1)^4\big[(K_2)^2+1\big]\Big]\Big\}.
\end{aligned}
        \label{Hamiltonian of bardeen model}
\end{equation}
For the line element \eqref{Bardeen metric}, the metric functions of $g_{tt}g_{xx}=-1$. With $\mathcal{R}=0$ in the reconstruction of Ref.~\cite{Zhang:2025ccx}, matching this line element to the general static metric gives $\mu=1$. Thus the structure function in the last line of Eq.~\eqref{constraint algebracl} is $E^1/(E^2)^2$. As $q\to 0$, Eq.~\eqref{Hamiltonian of bardeen model} reduces to the Hamiltonian constraint of spherically symmetric GR with $G=1$ \cite{Zhang:2024ney},
\begin{equation}  
    \begin{aligned}[b]
        H^{\rm G}_{\rm cl}
        &= -\frac{1}{2\sqrt{E^1}}\Biggl[
        E^2 + 2 E^1 K_1 K_2 + E^2 (K_2)^2 \\
        &\quad + \frac{3(\partial_x E^1)^2}{4 E^2}
        - \partial_x\Biggl(\frac{E^1 \partial_x E^1}{E^2}\Biggr)
        \Biggr].
    \end{aligned}
    \label{GR Hamiltonian}
\end{equation}
The effective corrections act only on the Hamiltonian constraint, while the diffeomorphism constraint retains the same form as in GR, given by
\begin{equation}
	H_x= \frac{1}{2} (2E^2 \partial_x K_2 - K_1 \partial_x E^1).
    \label{diffeomorphism constraint}
\end{equation}

Next, we solve the dynamical equations of this effective Hamiltonian to obtain the corresponding static spherically symmetric metric, Eq.~\eqref{spacetime metric}. Firstly, we choose the areal gauge $E^1=x^2$. Then, in order to write the metric in a diagonal form in Schwarzschild coordinates, we choose $K_2=0$ to ensure that the shift vector $N^x=0$. This is also known as the static condition. Finally, we obtain
\begin{equation}
E^2=\frac{x \left(q^2+x^2\right)^{3/4}}{\sqrt{\left(q^2+x^2\right)^{3/2}+c_1 x^2}}
\label{E2 static}
\end{equation}
and
\begin{equation}
N=\frac{c_2 \sqrt{\left(q^2+x^2\right)^{3/2}+c_1 x^2}}{\left(q^2+x^2\right)^{3/4}}.
\label{N static}
\end{equation}
Setting the integration constants $c_1=-2M_{\rm B}$ and $c_2=1$ gives $N^2=x^2/(E^2)^2=f(x)$, with $f(x)$ given by Eq.~\eqref{Bardeen metric}. The static, spherically symmetric vacuum solutions obtained in this way belong to the Bardeen family.

\section{Scalar field collapse in the effective spacetime}\label{section 3}
This section consists of two parts. In Sec.~\ref{section 3A}, we couple a scalar field within the Bardeen effective Hamiltonian framework and derive the constraint equations and equations of motion used to study gravitational collapse. In Sec.~\ref{section 3B}, we present and discuss the numerical results.

\subsection{Equations of motion} \label{section 3A}
To study the evolution of the scalar field in the effective spacetime, we need to couple the gravitational field to the matter field. In the Hamiltonian formalism, the simplest coupling scheme is as follows:
\begin{equation}
	H^{\rm T}_{\rm eff}=H^{\rm B}_{\rm eff}+H^{\rm M}_{\rm eff},
    \label{total Hamiltonian constraint}
\end{equation}
\begin{equation}
	H^{\rm T}_{x}=H_x+H^{\rm M}_{x},
    \label{total diff constraint}
\end{equation}
where $H^{\rm B}_{\rm eff}$ represents the gravitational part constructed in Sec.~\ref{section 2} and $H^{\rm M}_{\rm eff}$ the matter part.

In phase space, $\phi(x)$ denotes the generalized coordinate of the scalar field and $P_{\phi}(x)$ its conjugate momentum \cite{Bojowald:2011js}. Their Poisson bracket is
\begin{equation}
	\{\phi(x),P_{\phi}(y)\}=\frac{1}{4 \pi} \delta(x,y).
    \label{Poisson bracket of scalar field}
\end{equation}
The diffeomorphism constraint of the scalar field reads:
\begin{equation}
	H^{s}_{x}=4 \pi\, \phi{'} \, P_{\phi},
    \label{diffeomorphism constraint of the scalar field}
\end{equation}
and the Hamiltonian constraint is
\begin{equation}
	H^{s}=4 \pi \frac{P_{\phi}^2}{2 (E^1)^\frac{1}{2} E^2} + 4 \pi \frac{(E^1)^\frac{3}{2} \phi{'}\,^2}{2 E^2} + 4 \pi (E^1)^\frac{1}{2} E^2 \frac{V(\phi)}{2},
    \label{Hamiltonian constraint of the scalar field}
\end{equation}
where $V(\phi)$ denotes the potential. In this work we consider a massless scalar field. In this case, the total diffeomorphism constraint $H^{\rm T}_{x}$ of the system is 
\begin{equation}
	H^{\rm T}_{x}= \frac{1}{2} (2E^2 K_2{'} - K_1 E^1{'})+4 \pi\, \phi{'} \, P_{\phi},
    \label{diffeomorphism constraint of our work}
\end{equation}
and the Hamiltonian constraint $H^{\rm T}$ is 
\begin{equation}
	H^{\rm T}= H^{\rm B}_{\rm eff}+4 \pi \frac{P_{\phi}^2}{2 (E^1)^\frac{1}{2} E^2} + 4 \pi \frac{(E^1)^\frac{3}{2} \phi{'}\,^2}{2 E^2}.
    \label{Hamiltonian constraint of our work}
\end{equation}
With the scalar field included, the total constraints \eqref{diffeomorphism constraint of our work} and \eqref{Hamiltonian constraint of our work} still close under the Poisson bracket. Since $\mu=1$ in the present theory, the structure function remains $E^1/(E^2)^2$, and these constraints satisfy the same algebra \eqref{constraint algebracl}.

To work in polar slicing, we choose the areal gauge $E^1=x^2$, which corresponds to the standard Schwarzschild radial coordinate. Then, to ensure that the metric is diagonal, we impose the ``polar condition", which in these variables is equivalent to $K_2=0$.

On all time slices, the Hamiltonian and diffeomorphism constraints should satisfy $H^{\rm T}=0$ and $H^{\rm T}_x=0$. Using the areal gauge and the polar condition, we obtain the first constraint equation
\begin{equation}
\frac{(E^2)'}{E^2}+\frac{(E^2)^2}{2 x \left(q^2+x^2\right)}-\frac{(E^2)^2 q^2}{x^3 \left(q^2+x^2\right)}-\frac{2 \pi  P_{\phi }^2}{\left(q^2+x^2\right)^{3/2}}-\frac{3 x}{2 \left(q^2+x^2\right)}-\frac{2 \pi  x^4 \left(\phi '\right)^2}{\left(q^2+x^2\right)^{3/2}}=0.
    \label{constraint equation 1}
\end{equation}
The polar condition also implies $\dot{K_2}=\{K_2,H^{\rm T} N + H^{\rm T}_{x} N^{x} \}=0$. Then, using Eq.~\eqref{constraint equation 1}, we obtain the second constraint equation,
\begin{equation}
	\frac{N'}{N}-\frac{(E^2)'}{E^2}-\frac{(E^2)^2}{x \left(q^2+x^2\right)}+\frac{2 (E^2)^2 q^2}{x^3 \left(q^2+x^2\right)}+\frac{2 x}{q^2+x^2}-\frac{q^2}{x \left(q^2+x^2\right)}=0.
    \label{constraint equation 2}
\end{equation}
Clearly, neither of these two equations contains time derivatives, and both constraint equations should be satisfied on each time slice. The two equations are written in this form so that the constraint equations are elliptic, making the numerical treatment of the evolution consistent with that of Choptuik \cite{Choptuik:1992jv}.

The two equations of motion for the scalar field are $\dot{\phi}=\{\phi,H^{\rm T} N + H^{\rm T}_{x} N^{x} \}$ and $\dot{P_{\phi}}=\{P_{\phi},H^{\rm T} N + H^{\rm T}_{x} N^{x} \}$. After applying the areal gauge and the polar condition, we obtain
\begin{equation}
	\dot{\phi}= \frac{N P_{\phi }}{E^2 x}.
    \label{scalar evolution equation 1}
\end{equation}
\begin{equation}
	\dot{P_{\phi}}=-\frac{N x^3 (E^2)' \phi '}{(E^2)^2}+\frac{x^3 N' \phi '}{E^2}+\frac{N x^3 \phi ''}{E^2}+\frac{3 N x^2 \phi '}{E^2}.
    \label{scalar evolution equation 2}
\end{equation}
In the four equations above, all phase-space variables and the lapse function are functions of the radial coordinate $x$ and the time coordinate $t$, prime $'$ denotes the derivative with respect to $x$, and dot $\dot{\phantom{x}}$ denotes the derivative with respect to $t$.

\subsection{Numerical results} \label{section 3B}

Eqs.~\eqref{constraint equation 1}--\eqref{scalar evolution equation 2} describe the evolution of the spacetime and the scalar field. The constraint equations contain no time derivatives. Starting from an initial profile $\phi(0,x)$ (Table~\ref{table sf}) and $P_{\phi}(0,x)=0$, we integrate the constraint equations for $E^2$ and $N$ from the origin outwards with a fourth-order Runge--Kutta scheme, subject to the regularity conditions $N(t,0)=1$ and $\phi'(t,0)=0$. Fixing the lapse to unity at the origin is a gauge choice, it makes the coordinate time equal to the proper time of the central observer. The scalar field and its conjugate momentum are then advanced to the next slice with the same fourth-order Runge--Kutta scheme, after which the constraints are solved again. The procedure is repeated until the black hole criterion is met or the prescribed maximum evolution time is reached. Spatial derivatives are evaluated with fourth-order finite differences on a non-uniform radial grid. At the outer boundary we impose the outgoing condition $\left[\partial_t(x\phi)+\partial_x(x\phi)\right]_{x=x_{\max}}=0,$ so that no radiation enters the computational domain.
 
\begin{table}[h]
  \centering
  \begin{ruledtabular}
    \begin{tabular}{ccc}
      Family & Initial data & Parameters \\
      \colrule
      I   & \(\phi(0,x)=p \exp[-(x/\sigma)^2]\) & \(p, \sigma\) \\
      II  & \(\phi(0,x)=p \, x^3 \exp[-((x-x_0)/\sigma)^2]\) & \(p,\sigma,x_0\) \\
      III & \(\phi(0,x)=p \, (1-\tanh{[((x-x_0)/\sigma)^2}])\) & \(p,\sigma,x_0\) \\
      IV  & \(\phi(0,x)=p \,  \exp[-((x-x_0)/\sigma)^2]\) & \(p,\sigma,x_0\) \\
    \end{tabular}
         \caption{Initial wave-packet profiles for four families of initial data for the massless scalar field. Each family of wave packets contains several tunable parameters. We consider only the effect of the amplitude on the evolution.}
    \label{table sf}
  \end{ruledtabular}
\end{table}

\begin{figure}[h]
    \centering
    \includegraphics[width=0.49\textwidth]{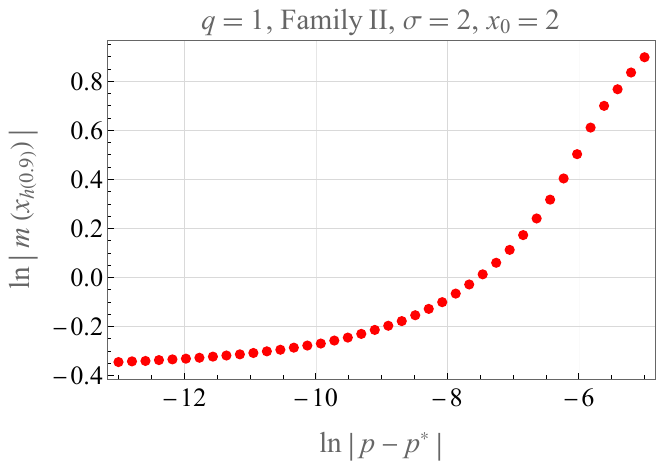}
    \hfill
    \includegraphics[width=0.49\textwidth]{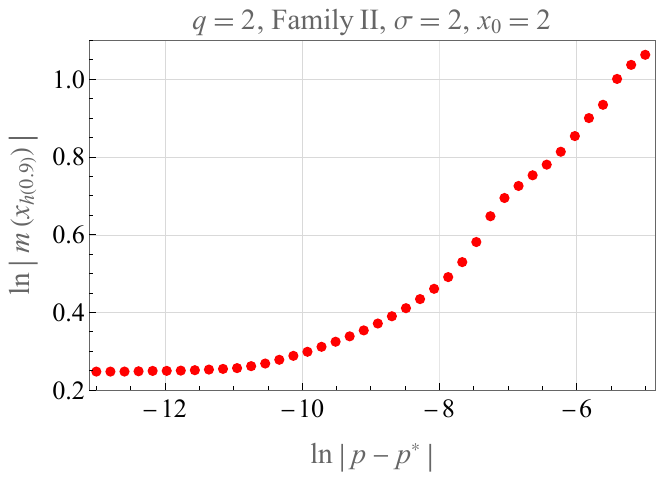}\\[1ex]
    \includegraphics[width=0.49\textwidth]{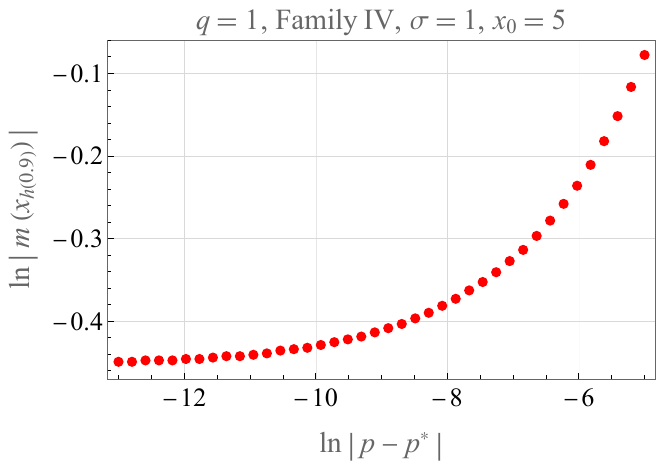}
    \hfill
    \includegraphics[width=0.49\textwidth]{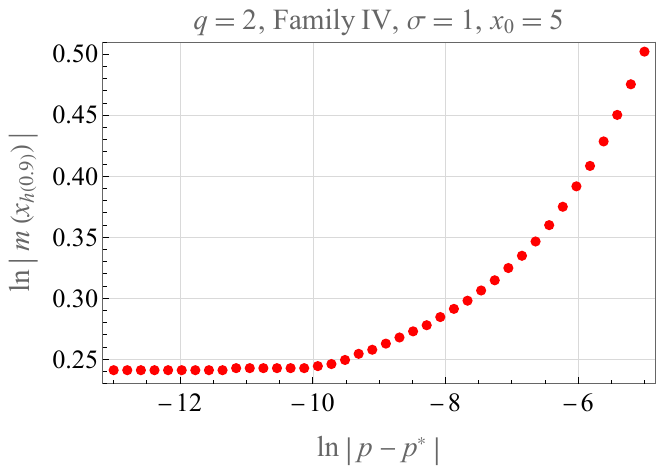}
    \caption{Mass at the formation criterion as a function of $\ln|p-p^{*}|$ for the second (upper row) and fourth (lower row) families of initial data. The left and right columns correspond to $q=1$ and $q=2$, respectively. In each panel the mass at the formation criterion approaches a finite lower bound as \(p\to p^{*+}\).}
    \label{P1 lnM}
\end{figure}

Black hole formation is monitored with the Misner--Sharp mass $$m(x)\equiv\frac{x}{2}\left(1-g^{\mu\nu}x_{,\mu}x_{,\nu}\right)=\frac{x}{2}\left[1-\frac{x^{2}}{(E^{2})^{2}}\right],$$ which measures the total energy enclosed within a sphere of areal radius $x$. In polar slicing the horizon itself corresponds to $E^2\to\infty$, which the code cannot reach. We therefore adopt the $2m/x=0.9$ as the horizon-formation proxy criterion. In the scans of the dependence on $p$ reported in Fig.~\ref{P1 lnM}, the evolution is stopped on the first slice at which \(2m/x\) reaches or exceeds this value. On this slice we define $m(x_{h(0.9)})$ as the Misner--Sharp mass at the $2m/x=0.9$ criterion. If the criterion is never met, the evolution is stopped at a prescribed maximum time.

We fix the wave-packet width and its center and vary only the initial amplitude $p$. The critical amplitude is located by a bisection search with all other parameters held fixed. The search is continued until the final interval $(p_{\rm sub},p_{\rm sup})$ is narrower than the smallest offset $|p-p^{*}|$ displayed in Fig.~\ref{P1 lnM}, so that every plotted point lies outside the final bisection interval and on the supercritical side. We define $p^{*}=(p_{\rm sub}+p_{\rm sup})/2$. 

Two different limitations are worth distinguishing here. The bisection interval can be made much smaller than the offsets plotted. The value of $p^{*}$ itself, however, carries a discretization uncertainty. Repeating the bisection with different grid parameters gives values of $p^{*}$ that are convergent and differ by about $10^{-6}$. Offsets $|p-p^{*}|$ smaller than this are therefore not meaningful, and in Fig.~\ref{P1 lnM} we display only $\ln|p-p^{*}|\ge-13$, corresponding to $|p-p^{*}|\simeq2.3\times10^{-6}$.

Figure~\ref{P1 lnM} shows the relation between the initial amplitude and the resulting mass at the formation criterion for supercritical evolutions. For this effective theory, the collapse of a massless scalar field exhibits Type~I critical behavior, the mass at the formation criterion approaches a finite lower bound as \(p\to p^{*+}\), rather than decreasing to zero as in a Type~II transition. Near \(p^*\), the mass at the formation criterion is nearly independent of \(p\), and it increases as the amplitude is raised further. This conclusion remains valid for the different families of initial scalar field profiles listed in Table~\ref{table sf}.

\begin{figure}[h]
    \centering
    \includegraphics[width=0.49\textwidth]{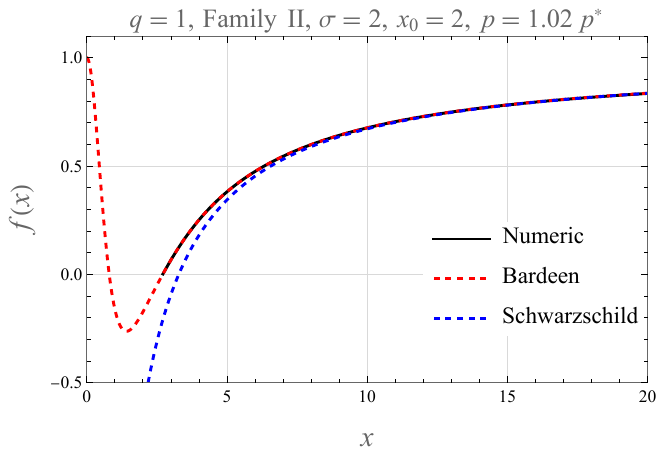}
    \hfill
    \includegraphics[width=0.49\textwidth]{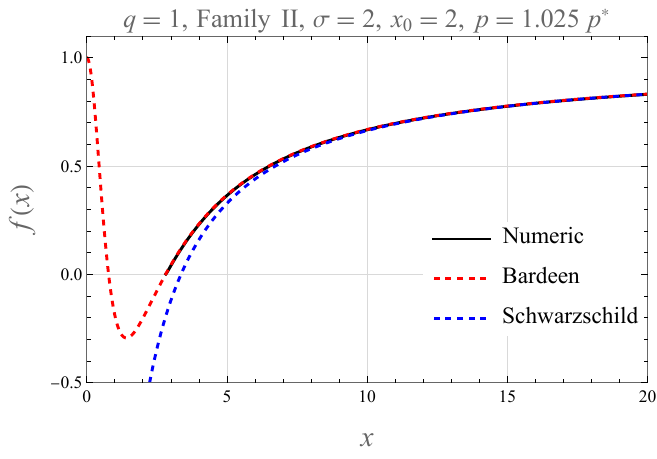}
    \hfill
    \caption{Metric function $f(x)=1-2m(x)/x$ for $q=1$ and the second family of initial data ($\sigma=2$, $x_0=2$) at the supercritical amplitudes $p=1.02\,p^*$ (left) and $p=1.025\,p^*$ (right). The solid black curve is the numerical metric function, shown for $x\ge x_{\rm h}$. The dashed red curve is the metric function of the static Bardeen solution, Eq.~\eqref{metric function Bardeen}, with $M_{\rm B}$ fixed by Eq.~\eqref{M_B} and drawn over $0\le x\le x_{\max}$. The dashed blue curve is the Schwarzschild metric function with the same mass parameter, $1-2M_{\rm B}/x$.}
    \label{P2 metric function}
\end{figure}

To examine the geometry produced by the collapse, we consider the second family of initial data (Table~\ref{table sf}) with $q=1$ at two supercritical amplitudes, $p=1.02\,p^*$ and $1.025\,p^*$. Unlike the amplitude scan of Fig.~\ref{P1 lnM}, in which the evolution is terminated at the criterion, here we continue each evolution far beyond the criterion, to a late slice on which the horizon is nearly formed, and evaluate the metric function there. The comparison is insensitive to the choice of this late slice.
\begin{equation}
f(x)=\frac{x^{2}}{(E^{2})^{2}}=1-\frac{2m(x)}{x},
\label{metric function numerical}
\end{equation}
where $m(x)$ is the Misner--Sharp mass. To compare with the static solution, we consider the Bardeen metric function
\begin{equation}
f_{\rm B}(x)=1-\frac{2M_{\rm B}\,x^{2}}{(x^{2}+q^{2})^{3/2}},
\label{metric function Bardeen}
\end{equation}
and fix the mass parameter $M_{\rm B}$ by requiring that $f_{\rm B}(x)$ coincide with $f(x)$ at the radius $x_{\rm h}$ at which $2m(x)/x$ attains its maximum, that is,
\begin{equation}
M_{\rm B}=m(x_{\rm h})\left(1+\frac{q^{2}}{x_{\rm h}^{2}}\right)^{3/2}
=\frac{x_{\rm h}}{2}\left[1-f(x_{\rm h})\right]\left(1+\frac{q^{2}}{x_{\rm h}^{2}}\right)^{3/2}.
\label{M_B}
\end{equation}
The comparison is shown in Fig.~\ref{P2 metric function} for $x\ge x_{\rm h}$. In both cases the numerical metric function follows the Bardeen form closely over a region extending several horizon radii outside $x_{\rm h}$, $|f_{\rm num}-f_{\rm B}|$ stays below $3\times10^{-3}$. By contrast, the Schwarzschild metric function with the same mass parameter, $1-2M_{\rm B}/x$, deviates substantially. The agreement at $x_{\rm h}$ follows from the definition of $M_{\rm B}$ and carries no information. The non-trivial statement is that a single parameter, fixed at one point, reproduces the numerical metric over a finite interval, which indicates that the exterior geometry produced in the collapse is well described by the Bardeen solution.

\begin{figure}[h]
    \centering
    \includegraphics[width=0.49\textwidth]{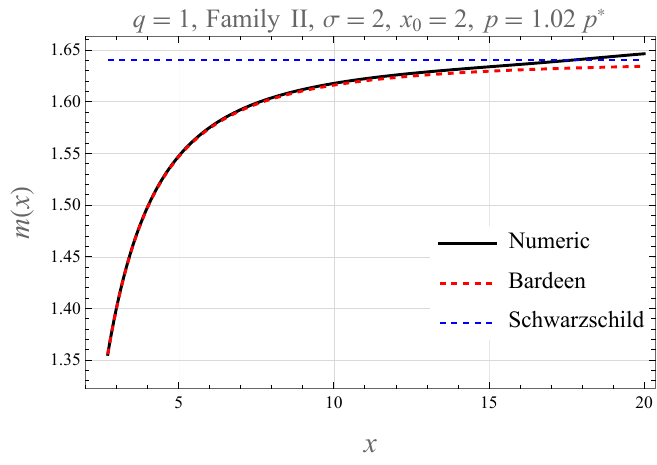}
    \hfill
    \includegraphics[width=0.49\textwidth]{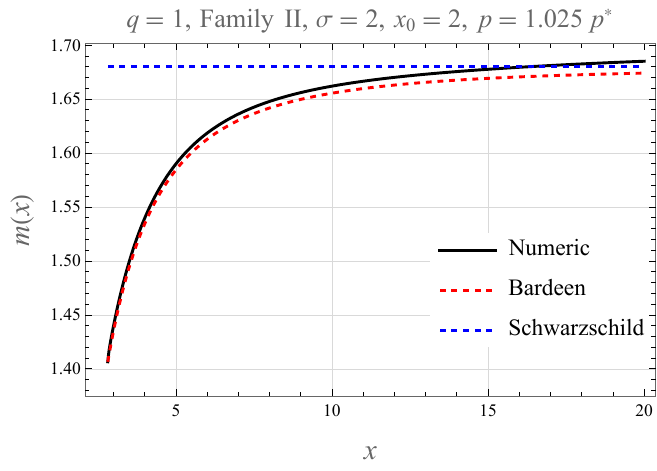}\\[1ex]
    \includegraphics[width=0.49\textwidth]{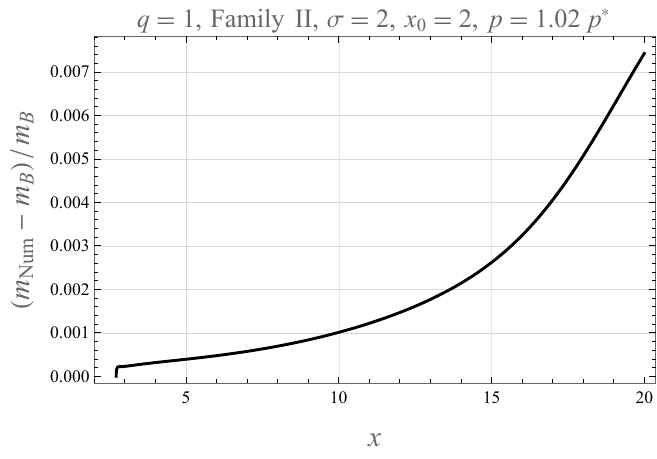}
    \hfill
    \includegraphics[width=0.49\textwidth]{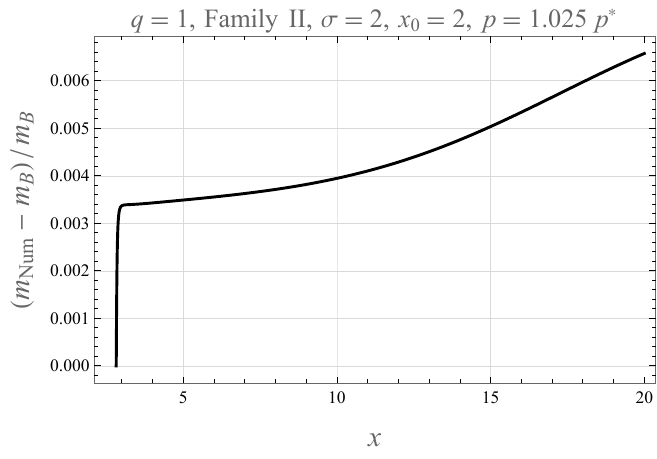}
    \caption{Misner--Sharp mass $m(x)$ (upper row) and the relative difference $\bigl(m_{\rm Num}-m_{\rm B}\bigr)/m_{\rm B}$ (lower row) for the same two amplitudes and slices as in Fig.~\ref{P2 metric function}: $p=1.02\,p^*$ (left) and $p=1.025\,p^*$ (right). In the upper row the solid black curve is the numerical mass, the dashed red curve is the mass function of the static Bardeen solution, Eq.~\eqref{mass function Bardeen}, with $M_{\rm B}$ fixed by Eq.~\eqref{M_B}, and the dashed blue line is the Schwarzschild value $m=M_{\rm B}$. The relative difference vanishes at the matching radius $x_{\rm h}$ by construction and remains below $1\%$ throughout the region shown.}
    \label{P3 ms mass}
\end{figure}

To characterize the exterior spacetime in terms of quasi-local energy, we show in Fig.~\ref{P3 ms mass} the Misner--Sharp mass for the same two amplitudes and on the same slices as in Fig.~\ref{P2 metric function}. The Misner--Sharp mass measures the energy enclosed within a sphere of areal radius $x$. The numerical $m(x)$ is compared with the mass function of the static Bardeen solution,
\begin{equation}
	m_{\rm B}(x)=\frac{M_{\rm B}\,x^{3}}{(x^{2}+q^{2})^{3/2}},
	\label{mass function Bardeen}
\end{equation}
with $M_{\rm B}$ fixed by Eq.~\eqref{M_B}, and with the Schwarzschild case $m=M_{\rm B}$ (blue dashed line). Just outside the horizon the numerical curve follows the Bardeen one closely and is clearly incompatible with the constant Schwarzschild value. The deviation that grows at larger radii is due to the scalar field still present outside the horizon. Since the Misner--Sharp mass is an integral quantity, the scalar energy enclosed is added to $m(x)$ as one moves outward.

These comparisons indicate that, on the slices considered, the geometry in the vicinity of the horizon is well described by the Bardeen solution with the mass parameter of Eq.~\eqref{M_B}, and that the endpoint of the collapse is expected to be a Bardeen black hole. The scalar field that remains outside the horizon at this stage is a transient rather than a static hair. The Bardeen black hole is stable against scalar perturbations, with all quasinormal modes decaying in time \cite{Fernando:2012yw}, so no stable scalar-hairy Bardeen black hole exists. This expectation cannot be verified with the present scheme. In polar slicing the horizon corresponds to $E^{2}\to\infty$, so the code terminates and the subsequent evolution, during which the residual scalar field is dispersed or swallowed, cannot be followed. Establishing the final state directly requires a gauge free of coordinate singularities, which we leave for future work.

\section{Conclusions}\label{section 4}

In this work, we construct an effective Hamiltonian constraint whose static, spherically symmetric vacuum solutions belong to the Bardeen family. The parameter $q$ is a length scale in this constraint, and the theory reduces to GR in the limit $q\to0$. The constraint is covariant, so the dynamics do not depend on the choice of coordinates, and the metrics obtained in different gauges are related by coordinate transformations.

We then couple a massless scalar field to this constraint and study its critical collapse in polar slicing. For the values of $q$ and the families of initial data considered here, the mass at the formation criterion approaches a finite lower bound as the initial amplitude approaches $p^{*}$ from the supercritical side. This mass gap is characteristic of Type~I behavior. Near $p^{*}$, the mass at the formation criterion is nearly independent of the amplitude and increases once the amplitude is raised further. The lower bound is larger for the larger value of $q$.

On a late slice after the formation criterion is satisfied, the numerical metric function $f(x)=1-2m(x)/x$ follows the static Bardeen form closely over the exterior region examined. The Misner--Sharp mass in the near-horizon region follows the corresponding Bardeen profile, whereas the Schwarzschild metric function with the same mass parameter does not. The mass parameter $M_{\rm B}$ of the Bardeen black hole is fixed by matching at the radius where $2m/x$ attains its maximum. Agreement at that point follows from the matching condition. The comparison away from it is the nontrivial check. The comparison between numerical and analytical metric functions indicates that the exterior geometry on the slices examined is well described by the Bardeen solution. The endpoint of the collapse is expected to be a Bardeen black hole, but the present scheme cannot follow the evolution after the horizon criterion is met.

The main limitation is the use of polar slicing. In this gauge the horizon corresponds to $E^{2}\to\infty$, so the evolution cannot be continued past the stage at which $E^{2}$ grows without bound. Neither the subsequent relaxation of the exterior nor the fate of the residual scalar field is then accessible. A formulation that remains regular across the horizon, such as horizon-penetrating coordinates of the Painlev\'e--Gullstrand or Kruskal--Szekeres type, is left for future work.

\acknowledgments
We acknowledge the valuable discussions with Guoyang Fu, Yunqi Liu, Li-Jie Xin, Xiangbao Ye, Cong Zhang, and Xiangdong Zhang. This work is supported by the Natural Science Foundation of China (Grant Nos.~12375055 and 12405072). It is also supported by the China Postdoctoral Science Foundation (Grant No.~2024M761914).

\bibliographystyle{utphys}
\bibliography{Ref}
\end{document}